\pdfoutput=1

\documentclass[journal]{IEEEtran}

\usepackage[utf8]{inputenc}
\usepackage[T1]{fontenc}
\usepackage{amsmath, amssymb}
\usepackage{graphicx}
\usepackage{cite}
\usepackage{bm}
\usepackage[hidelinks]{hyperref}

\usepackage{siunitx}

\begin{document}

\title{Magnetohydrodynamic Theory of Ionizing Deflagration Current Sheets}

\author{Daniel~W.~Crews,~\IEEEmembership{Member,~IEEE,}
        Ralph~Kube,
        Eric~T.~Meier,
        Andrew~S.~Richardson,
        and~Whitney~R.~Thomas
\thanks{This work has been submitted to the IEEE for possible publication. Copyright may be transferred without notice, after which this version may no longer be accessible.}%
\thanks{The authors are with Zap Energy, Everett, WA 98203 USA
        (e-mail: daniel.crews@zap.energy).}%
\thanks{Conflict of interest: The authors are employed by Zap Energy, a private company
        developing fusion energy technology.}%
}

\markboth{}{}

\maketitle

\begin{abstract}
Coaxial plasma accelerators operating in deflagration mode supply the plasma of flow Z-pinch devices.
In this mode a current sheet ionizes neutral gas permeated by magnetic flux and exhausts plasma at high speed.
Here, the deflagration current sheet is treated as a steady discontinuity powered by Poynting flux alone.
The conservation laws admit a family of exhaust states parameterized by the ratio of magnetic fields
across the sheet, a Hugoniot curve.
Plasma heating is not prescribed, instead arising self-consistently from the conservation relations.
The deflagration Hugoniot attains its greatest mass flux at a Chapman--Jouguet state, where the exhaust
is choked at the fast magnetosonic speed.
When ionization cost is included, fully ionized exhaust is possible only when the upstream ratio of electric 
to magnetic fields exceeds 85\% of the critical ionization velocity.
The load voltage of the choked state is found to vary as the cube of current and inversely with mass flow.
While further closure requires knowledge of ionization kinetics and transport, the Rankine--Hugoniot 
relations presented here remain valid in any case.
\end{abstract}


\section{Introduction}
\label{sec:intro}

\IEEEPARstart{P}{lasma} accelerators serve as plasma sources for flow Z pinch devices~\cite{Shumlak2020}, as plasma thrusters~\cite{Cheng1971}, 
and as drivers of laboratory-scale astrophysical jets~\cite{Underwood2017}. 
Two operating modes have been recognized since the early experiments of Marshall and Mather~\cite{Marshall1960, Mather1964}: 
propagating, detonation-like, mass-accumulating current sheets called snowplows~\cite{Hart1962},
and quasi-stationary, deflagration-like current sheets with high exhaust speed~\cite{Cheng1970}.
In the deflagration mode, a current sheet separates neutral gas, permeated by magnetic flux, from flowing magnetized plasma.
Such sheets are fed by electromagnetic power and neutral gas, ionize the gas within them, and exhaust plasma at high speed.
This paper presents a Rankine--Hugoniot model of the deflagration mode with a Chapman--Jouguet condition, incorporating the
ionization energy and resistivity.
Because the elements of such a model are spread across multiple literatures, it is necessary to review these first.

The energetics of neutral gas ionization in motion relative to a magnetized plasma were first
considered by Alfv\'{e}n~\cite{Alfven1954, Alfven1960}, who proposed that ionization occurs when the kinetic energy per particle of relative 
motion reaches the ionization energy, a threshold since confirmed in laboratory experiments~\cite{Brenning1992}.
Separately, a body of theory from the 1960s onwards treated ionizing shocks in electromagnetically driven shock 
tubes~\cite{Gross1965, Liberman1981} and, by extension of combustion-wave theory to conducting gases, 
exothermic detonation and deflagration waves in applied fields~\cite{Gordon1965}.

These studies contained the elements needed for a theory of deflagration in plasma accelerators, but did not
themselves treat the problem.
For instance, ionizing-shock theory considers a Chapman--Jouguet hypothesis in analogy to ordinary detonation theory, but
it describes a shock front propagating into a gas at rest~\cite{Kunkel1961}.
Exothermic-wave theory established that the Chapman--Jouguet condition holds at the fast magnetosonic 
speed when the magnetic field is parallel to the wave front~\cite{Gross1960, Helliwell1963},
and noted, without pursuit, a deflagration solution with non-zero upstream electric field~\cite{Gordon1967}.
There, however, heat release is considered prescribed by chemical reaction, and the electromagnetic field draws energy
from the wave instead of supplying it~\cite{Frankenthal1973}.

For plasma accelerators in particular, Cheng~\cite{Cheng1970} applied such Rankine--Hugoniot reasoning with a 
prescribed heat release to describe the deflagration mode of the coaxial gun.
Later, Loebner \emph{et al.}~\cite{Loebner2015} verified the mass and momentum relations (Rayleigh relations) 
from measurements of upstream and downstream states. Closure of the energy balance, which is needed to obtain a Hugoniot
curve for an electromagnetically driven wave, was identified as an open question~\cite{Loebner2017}.
The present work is such a self-consistent closure by correctly treating the magnetic enthalpy.

The self-field magnetoplasmadynamic (MPD) thruster literature treats a closely related problem. 
Quasi-one-dimensional analyses at large magnetic Reynolds number showed that the current concentrates 
in a thin inlet layer; the flow beyond it is choked at the magnetosonic speed at a throat or along a constant-area channel; 
and these properties fix the voltage for a given current and mass flow rate~\cite{King1981, MartinezSanchez1991}.
This inlet layer, a resistive boundary layer in those analyses, is a deflagration in the Rankine--Hugoniot sense.
There, the propellant enters as a conducting fluid with its own pressure and momentum and is accelerated by the current layer.

Further bodies of work bear on the internal structure of a deflagration sheet.
The first body concerns mass-loading of a flowing magnetized plasma by neutral pick up.
Biermann \emph{et al.}~\cite{Biermann1967}, studying the solar wind flowing past a comet, found that the
addition of newly ionized mass alone can choke a flow.
Further, the critical velocity experiments, Sherman~\cite{Sherman1973} described the separation of newly formed charges as the origin of
the force on the plasma, and the ring distributions which pick-up ions populate are known to drive kinetic
instabilities~\cite{Wu1972, Raadu1978}.
The second body concerns the Hall effect in plasma accelerators.
Morozov and Solov'ev~\cite{Morozov1980} characterized the conduction of current by ions through a replacement factor,
which compares the current with the supply of ions.
This conduction of current by ions results in depletion of plasma near the anode, known as anode starvation,
which appears as an anode fall voltage~\cite{Hugel1980} and correlates with the electron Hall parameter~\cite{Gallimore1993}.

This paper combines elements of the aforementioned literature by treating the deflagration current sheet as a plasma 
formation process in which neutral gas is ionized and picked up into the moving plasma.
With ionization cost and resistivity included, the total heating is fixed by the conservation laws, 
from which specific entropy is found to be locally maximized at the magnetosonic choking point.
Whether this choked state is realized depends on the flow downstream, as in the thruster analyses, and is not treated here.

The paper is organized as follows. Section~\ref{sec:model} states the ideal model and derives the jump conditions,
the Hugoniot curve, and its Chapman--Jouguet state, which is shown to be a local maximum of the exhaust entropy.
Section~\ref{sec:ionization} introduces the ionization cost through the critical ionization velocity and considers resistive dissipation.
Section~\ref{sec:hall} takes up the Hall effect, the conduction of current by ions as polarization current, and the electrode layers.
Section~\ref{sec:coax} applies the planar results radius by radius in coaxial geometry and obtains the load impedance of the sheet.

\section{Ideal Ionization--Deflagration Theory}
\label{sec:model}

The salient features of ionization--deflagration current sheets with perfectly conducting exhaust
are clearest in an ideal limit.
This ideal limit occurs when the ionization energy is negligible, the exhaust is ideally conducting,
the sheet is steady and at rest, there is no plasma upstream of it, and the
momentum, pressure, and enthalpy of the incoming neutral gas are negligible.

Given these premises, the mass, momentum, and energy relations take a form close to standard Rankine--Hugoniot theory, 
even with no prescribed heat release.
Section~\ref{sec:premises} defines the ideal sheet and justifies its premises, and Section~\ref{sec:jump} derives the jump conditions, 
whose permissible states form a one-parameter family in the magnetic field ratio across the jump.
Section~\ref{sec:hugoniot} casts this family as a Hugoniot curve in the total pressure, on which states of constant mass flux lie along Rayleigh lines.
As in standard theory, a Chapman--Jouguet state is identified in Section~\ref{sec:cj}, where the Rayleigh line of greatest mass flux is tangent
to the Hugoniot, the exhaust speed equals the signal speed, in this case the fast magnetosonic speed, and the entropy of the exhaust is locally greatest.

\subsection{Definition of the Ideal Sheet}
\label{sec:premises}
An ionization--deflagration current sheet is a discontinuity between neutral gas permeated by magnetic flux 
and flowing magnetized plasma, within which mass is picked up into the flowing plasma.
An ideal sheet is a stationary one that picks up its mass from rest, that pays nothing for ionization, and
that exhausts an ideally conducting plasma.
The sheet is powered entirely by the Poynting flux supplied by the driving circuit, which is converted in part to the 
enthalpy flux and kinetic power of the plasma exhaust. 

\begin{figure}[!t]
  \centering
  \includegraphics[width=\columnwidth]{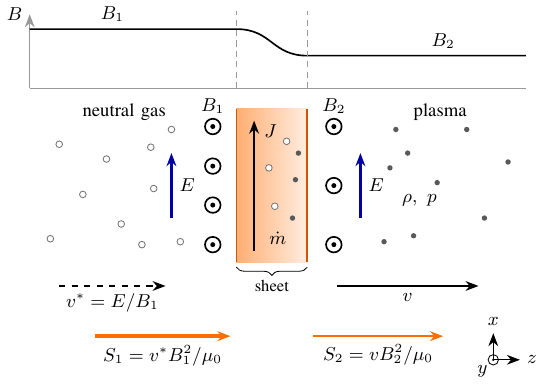}
  \caption{Planar deflagration current sheet in its rest frame, with the magnetic
    field directed out of the page (in a coaxial accelerator, $z$ is axial, $x$ is
    radial, and $B$ is azimuthal). Upstream (left), neutral gas is permeated by
    magnetic field $B_1$; downstream (right), plasma of density $\rho$ and
    pressure $p$ flows at speed $v$ in field $B_2 < B_1$. Neutral gas is ionized
    and loaded into the flow within the sheet at mass flux $\dot m$. The electric
    field $E$ is uniform, and the speed $v^{*} = E/B_1$ measures the inlet
    Poynting flux, $S_1 = v^{*} B_1^2/\mu_0$. The current density $J$ supports
    the jump from $B_1$ to $B_2$, and $S_1$ is converted into flow power and the
    residual Poynting flux $S_2$.}
  \label{fig:sheet}
\end{figure}

For a theory of jump conditions to be valid, the sheet need only be locally planar, that is, thin compared with its radius of 
curvature and with the scale of variation along it.
Further, a magnetic field component normal to the sheet is not treated; the magnetic field is taken to lie in the plane
of the sheet, so that exhaust leaves along its normal.
The jump relations that follow hold point by point along the sheet.
Figure~\ref{fig:sheet} illustrates the planar case, in which the jump relations are also uniform.

\subsubsection{Neglect of the neutral gas}
The gas upstream of the current sheet is neutral, and its momentum, pressure, and enthalpy
are negligible compared to those of the exhaust plasma.
To see this, consider that gas delivered by puff valves approaches the sheet at
a speed $v_n$ on the order of its sound speed, about $1$~km/s for deuterium at
room temperature.
As will be seen in Section~\ref{sec:ionization}, a fully ionized exhaust requires the reference speed $v^*$
defined below to exceed a speed close to Alfv\'{e}n's critical
velocity for ionization, $39$~km/s for deuterium supplied as molecular gas, once 
dissociation energy is taken into account.
The momentum flux and pressure of the gas are then smaller than the upstream
magnetic pressure by a factor of order $v_n/v^*$, a few percent even in the
very weakest deflagrations dominated by ionization cost, while its kinetic
power and enthalpy flux are smaller than the Poynting flux by order $(v_n/v^*)^2$.
The gas is accordingly taken to be at rest and pressureless.
Permeated by a magnetic field $B_1$ and carrying no current, the
upstream region is, to the field, a vacuum.

\subsubsection{Plasma state and electric field continuity}
Within the sheet the gas is ionized and joins the plasma, which leaves with
density $\rho$, speed $v$, thermal pressure $p$, and magnetic field $B_2$.
Because the sheet is stationary, Faraday's law makes the electric field $E$
uniform across it, and because the exhaust conducts ideally, that field is fixed by
the flow. Hence
\begin{equation}
  E = v B_2 = v^* B_1,
  \label{eq:ideal}
\end{equation}
where $v^*\equiv E/B_1$ serves as a reference speed for the problem.

\subsection{The Rankine--Hugoniot conditions}
\label{sec:jump}
The only significant power entering the sheet is the Poynting flux $E B_1/\mu_0$.
Since the electric field is continuous across the sheet, a fraction $B_2/B_1$ of it leaves 
with the field carried by the exhaust, and the remainder is converted to the flow power
associated with the plasma's enthalpy and kinetic energy.
With $\dot{m}$ the mass ionized per unit area and time, the conservation of
mass, momentum, and energy across the sheet read
\begin{align}
  \rho v &= \dot{m}, \label{eq:mass} \\
  \rho v^2 + p + \frac{B_2^2}{2\mu_0} &= \frac{B_1^2}{2\mu_0},
  \label{eq:momentum} \\
  \left(\tfrac{1}{2}\rho v^2 + \frac{\gamma}{\gamma-1}p\right)v
    + \frac{E B_2}{\mu_0} &= \frac{E B_1}{\mu_0}.
  \label{eq:energy}
\end{align}
That is, an ideal ionization--deflagration current sheet loads mass into the plasma while powered purely by Poynting flux. 
Substituting \eqref{eq:ideal}, the energy relation simplifies to
\begin{equation}
  \frac{1}{2}\rho v^2 + \frac{\gamma}{\gamma-1}p
    = B_2\,\frac{B_1-B_2}{\mu_0}.
  \label{eq:energy-simple}
\end{equation}

The exhaust $\beta$ and ram pressure in an ideal deflagration then follow.
Equations~\eqref{eq:momentum} and~\eqref{eq:energy-simple} are solved in terms of 
$\beta_{\mathrm{th}} \equiv p/p_{B2}$ and $\beta_{\mathrm{ram}} \equiv \rho v^2/p_{B2}$
where $p_{B2} = B_2^2/2\mu_0$.
Letting $r\equiv B_1/B_2$, the momentum relation becomes
$1 + \beta_{\mathrm{th}} + \beta_{\mathrm{ram}} = r^2$ and the energy relation
$\tfrac{1}{2}\beta_{\mathrm{ram}} + \gamma/(\gamma-1)\beta_{\mathrm{th}} = 2(r-1)$,
whence
\begin{align}
  \beta_{\mathrm{th}} &= \frac{\gamma - 1}{\gamma + 1}\,(r - 1)(3 - r) ,
  \label{eq:beta-th} \\
  \beta_{\mathrm{ram}} &= \frac{2}{\gamma + 1}\,(r - 1)(\gamma r + 2 - \gamma) .
  \label{eq:beta-ram}
\end{align}
The downstream state is thus a one-parameter family of permissible jumps in the field ratio $r$,
with no heat release prescribed.
Since the pressure cannot be negative, \eqref{eq:beta-th} confines steady deflagration solutions
to $1 < r < 3$.

\subsection{Deflagration Hugoniot and Rayleigh Lines}
\label{sec:hugoniot}
In gas dynamics the jump conditions are displayed in the plane of pressure and
specific volume, where the energy relation traces the Hugoniot curve and the
mass and momentum relations a straight Rayleigh line.
The same construction is available here, with the total pressure in place of
gas pressure and the field ratio $r$ in place of the specific volume.

\subsubsection{The Hugoniot curve}
Let $p_B \equiv B^2/2\mu_0$ denote magnetic pressure and
$p_\text{tot} \equiv p + p_B$ the total pressure, which upstream is $p_{B1}$
alone.
The ratio of downstream to upstream total pressure is then
\begin{equation}
  P \equiv \frac{p_{\text{tot},2}}{p_{\text{tot},1}} = \frac{1 + \beta_{\mathrm{th}}}{r^2},
  \label{eq:P-def}
\end{equation}
and with~\eqref{eq:beta-th} the permissible states lie on the curve
\begin{equation}
  P_H(r) = \frac{1}{r^2}\left[1 + \frac{\gamma - 1}{\gamma + 1}\,(r - 1)(3 - r)\right],
  \quad 1 < r < 3 .
  \label{eq:hugoniot}
\end{equation}
This is the Hugoniot of the ideal sheet. It leaves the point $(1,1)$, where
there is no sheet, and falls monotonically to $(3, 1/9)$, where the exhaust is
cold; throughout, $P < 1$.
Every permissible state is therefore an expansion, and the curve has a
deflagration branch only.
A compressive, detonation-like branch would require the gas to enter the sheet
with momentum of its own, as it does when the sheet advances into the gas and
sweeps it up as a snowplow~\cite{Hart1962}.

\subsubsection{Rayleigh lines}
The permissible states across the jump occur at the intersection of the Hugoniot curve
with the Rayleigh line, which follows from combining the mass and momentum relations.
From~\eqref{eq:ideal} the exhaust speed is $v = r v^*$, and by~\eqref{eq:mass} 
the ram pressure is $\rho v^2 = \dot m v$, so that the momentum relation~\eqref{eq:momentum}, 
written as $p_{B1} = p_\text{tot} + \dot m v$, becomes
\begin{equation}
  P = 1 - \mu r, \qquad \mu \equiv \frac{\dot m\, v^*}{p_{B1}}.
  \label{eq:rayleigh}
\end{equation}
The quantity $p_{B1}/v^*$ is the mass flux the upstream magnetic
pressure $p_{B1}$ could bring up to speed $v^*$ if it were converted entirely to momentum.
The product $\mu r = \dot m v/p_{B1}$ is accordingly the fraction of $p_{B1}$
converted to momentum flux of the exhaust, and the Rayleigh line~\eqref{eq:rayleigh}
states that the remainder, $P$, is left over as the exhaust's total pressure.
Rayleigh lines thus form a pencil of straight lines through the point $(0,1)$.

\begin{figure}[!t]
  \centering
  \includegraphics{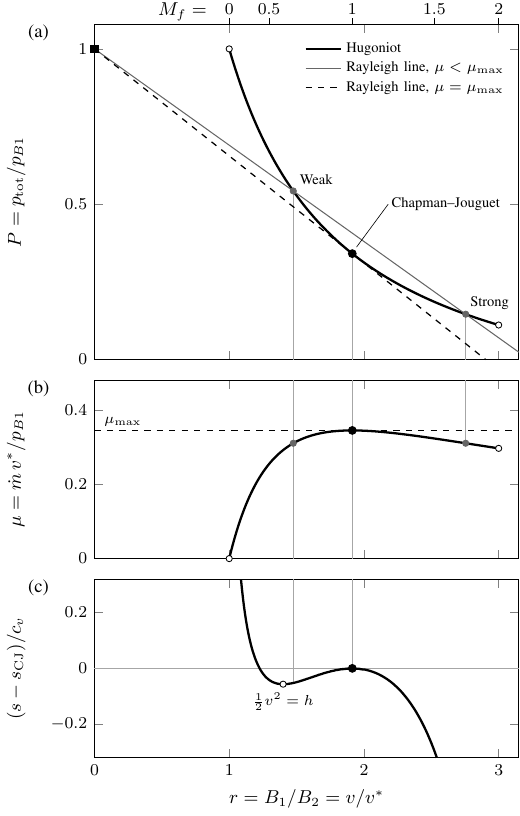}
  \caption{Ideal ionization--deflagration model for $\gamma = 5/3$.
    (a)~Hugoniot~\eqref{eq:hugoniot} in the $(r,P)$ plane, with Rayleigh
    lines~\eqref{eq:rayleigh} through $(0,1)$ (square).
    The line with $\mu < \mu_{\max}$ (here, $\mu = 0.31$) meets the Hugoniot at a weak
    and a strong deflagration; the line with $\mu = \mu_{\max} \approx 0.344$ is
    tangent to it at the Chapman--Jouguet state, $r \approx 1.91$.
    The Hugoniot runs from $(1,1)$, where there is no sheet, to $(3,1/9)$, where
    the exhaust pressure vanishes (open circles).
    The top scale gives the fast magnetosonic Mach number $M_f$ of the exhaust.
    (b)~Mass flux~\eqref{eq:mu-H} along the Hugoniot. The grey points are the
    weak and strong states of~(a); the dashed line is the maximum, which lies at $M_f = 1$.
    (c)~Specific entropy $s$ of the exhaust along the Hugoniot at fixed $E$ and
    $B_1$, relative to its value at the Chapman--Jouguet state and in units of
    the specific heat $c_v$. That state is a local maximum; the minimum (open
    circle) lies where $\tfrac{1}{2}v^2 = h$.}
    \label{fig:hugoniot}
\end{figure}

\subsubsection{Weak and strong deflagrations}
The Rayleigh line intersects with the Hugoniot in at most two points, shown in Fig.~\ref{fig:hugoniot}.
Using $\mu = \beta_{\mathrm{ram}}/r^3$, the mass flux along the Hugoniot is
\begin{equation}
  \mu_H(r) = \frac{2}{\gamma + 1}\,\frac{(r - 1)(\gamma r + 2 - \gamma)}{r^3} ,
  \label{eq:mu-H}
\end{equation}
which vanishes at $r = 1$, rises to a maximum $\mu_{\max}$, and falls again.
For $\mu < 8/27$ the line meets the Hugoniot once in a weak deflagration.
For $8/27 < \mu < \mu_{\max}$ it meets it twice, in a weak deflagration 
and a strong deflagration.
At $\mu = \mu_{\max}$ the Rayleigh line is tangent to the Hugoniot, and 
for $\mu > \mu_{\max}$ there is no solution. %

\subsubsection{Exclusion of the strong branch}
Strong deflagrations are inaccessible, as a brief look at the interior of an ideal deflagration sheet shows.
Namely, the conservation laws~\eqref{eq:mass}--\eqref{eq:energy} remain valid from before the sheet
up to any location within the sheet, interpreting $\dot m$ as the mass accumulated up to a given location.
The interior states therefore trace along the Hugoniot from $r = 1$, with accumulated mass flux given by~\eqref{eq:mu-H}.
Since mass is only added, the trace cannot pass the maximum of $\mu_H$, thereby making the strong branch unreachable.
As a further consequence, choked exhaust, i.e., the Chapman--Jouguet state, is arrived at as the limit of the weak branch.
However, the actual sheet structure depends on resistivity, plasma--neutral friction, and 
ionization reaction kinetics, some points of which are considered in Section~\ref{sec:ionization}.

\subsubsection{The ideal exhaust temperature}
The specific internal energy $e = p/[(\gamma-1)\rho]$ of the ideal deflagration's exhaust essentially matches
the reference specific kinetic energy, $v^{*2}/2$.
This follows from combining~\eqref{eq:beta-th} and~\eqref{eq:beta-ram} as
\begin{equation}
  \frac{e}{\tfrac{1}{2}{v^*}^2} = \frac{r^2(3 - r)}{\gamma r + 2 - \gamma} .
  \label{eq:temperature}
\end{equation}
The right-hand side varies little with $r$.
For $\gamma = 5/3$ the right-hand side is $1$ at $r = 1$, rises to $1.19$ at $r = 1.58$, and is $1.13$ at $\mu=\mu_{\max}$.
The exhaust of an ideal sheet therefore has
\begin{equation}
  e \approx \tfrac{1}{2}{v^*}^2
\end{equation}
to within twenty percent, whatever the mass flux, on the weak branch.
The temperature of a fully ionized exhaust with ions of mass $m_i$ and electrons at a common temperature,
$kT = (\gamma - 1)\,m_i e/2$, is thus set by the reference speed, that is, by
the ratio of electric to magnetic field, and hardly at all by how much mass the sheet takes up.
In a coaxial accelerator this ratio is of voltage to current, or the impedance,
which is further discussed in Section~\ref{sec:coax}.

\subsection{Mass-loaded Chapman--Jouguet State}
\label{sec:cj}
The mass flux~\eqref{eq:mu-H} is greatest where $d\mu_H/dr = 0$, which with $x \equiv r - 1$ is
\begin{equation}
  \gamma x^2 + (4 - 2\gamma)\,x - 2 = 0 ,
  \label{eq:cj-poly}
\end{equation}
with the single positive root
\begin{equation}
  r_\mathrm{CJ} = 1 + \frac{\gamma - 2 + \sqrt{\gamma^2 - 2\gamma + 4}}{\gamma} .
  \label{eq:r-cj}
\end{equation}
At this state the Rayleigh line is tangent to the Hugoniot, which is the Chapman--Jouguet (CJ) condition of ordinary gas-dynamic theory.
For $\gamma = 5/3$, the dimensionless values of the Chapman--Jouguet deflagration solution are $r_\mathrm{CJ} = 1.914$, $\mu_{\max} = 0.344$,
$\beta_{\mathrm{th}} = 0.248$, and $\beta_{\mathrm{ram}} = 2.41$.

\subsubsection{Fast magnetosonic choking}
As in gas dynamics, at the Chapman--Jouguet point the exhaust moves at the signal velocity,
in this case the fast magnetosonic speed $c_f$, with $c_f^2 \equiv (\gamma p + B_2^2/\mu_0)/\rho$.
This can be seen by noting that the fast Mach number of the exhaust is
\begin{equation}
  M_f^2 = \frac{v^2}{c_f^2}
        = \frac{\beta_{\mathrm{ram}}}{2 + \gamma\beta_{\mathrm{th}}} .
  \label{eq:Mf}
\end{equation}
Then setting $M_f = 1$ and using the momentum relation gives
$\beta_{\mathrm{th}} = (r^2 - 3)/(\gamma + 1)$, which
with~\eqref{eq:beta-th} is again~\eqref{eq:cj-poly}.
Weak deflagrations therefore exhaust below the fast speed, strong
ones above it, and at the point of maximum mass loading exactly at $M_f=1$.
This is the Chapman--Jouguet condition in the form established for
exothermic waves in a transverse field~\cite{Gross1960, Helliwell1963}.

\subsubsection{Specific entropy of the exhaust}
Ionization--deflagration is an irreversible process in which gas is ionized, heated, and accelerated.
The specific entropy $s$ of the exhaust shows how this heating competes with the dilution of the plasma by the added mass.
Let $s\equiv c_v\ln(p/\rho^\gamma)$ be the specific entropy of the exhaust, with $c_v$ the specific heat at constant volume.
Along the Hugoniot, at fixed $E$ and $B_1$,
\begin{equation}
  T\,ds = \left(\tfrac{1}{2}v^2 - h\right) d\ln\dot m ,
  \label{eq:Tds}
\end{equation}
where $h = \gamma p/[(\gamma-1)\rho]$ is the specific enthalpy.
Equation~\eqref{eq:Tds} is an identity along the Hugoniot, where $\tfrac{1}{2}v^2$ and $h$ are book-keeping terms.

Since $p$ and $\rho$ are known along the Hugoniot,~\eqref{eq:Tds} integrates at once. Up to an additive constant,
\begin{equation}
  \frac{s}{c_v} = \ln\!\Big(
    \frac{\beta_{\mathrm{th}}}{\mu^{\gamma}\, r^{2-\gamma}}\Big) ,
  \label{eq:entropy}
\end{equation}
shown in Fig.~\ref{fig:hugoniot}c, which is just $\ln(p/\rho^\gamma)$ written with $p=\beta_{\mathrm{th}}p_{B1}/r^2$
and $\rho=\dot m/ (rv^*)$.
It diverges at both ends of the Hugoniot: to $+\infty$ as $r \to 1$, where $P \to 1$ and the exhaust is vanishingly tenuous, 
and to $-\infty$ as $r \to 3$, where $\beta_{\mathrm{th}} \to 0$ and it is cold.

From~\eqref{eq:Tds}, the entropy reaches local extrema at two states.
In the weakest sheets the exhaust is hot and vanishingly tenuous, and its specific entropy is high; 
as the mass flux rises the temperature changes little, while the density grows, and $s$ falls.
It reaches a local minimum where $\tfrac{1}{2}v^2 = h$, at $r = 2 - 1/\gamma$, beyond which the sign changes and $s$ rises again.
The local maximum occurs where $\dot m$ is stationary, and this is the Chapman--Jouguet state.

\section{Ionization Cost and Ohmic Dissipation}
\label{sec:ionization}

The ideal sheet of Section~\ref{sec:model} delivers a warm exhaust, since by
Eq.~\eqref{eq:temperature} the exhaust's internal energy per unit mass
stays within twenty percent of $\tfrac{1}{2}v^{*2}$. 
However, two potentially important effects are neglected in the ideal sheet. 
The first is that the energy spent on ionizing the gas is not available as heat. 
The second is that while the jump conditions fix how much heat appears in the exhaust, 
they do not describe how it is deposited or divided between ions and electrons. 
This section considers first the ionization cost and then Ohmic dissipation.
First, the cost of ionization is found to lower the exhaust temperature, raise the
choked mass flux by at most twelve percent, and set a lower limit on
$v^*$ below which a fully ionized exhaust does not exist. 
Second, the Ohmic share of power given up by the incoming Poynting flux is set by the ratio of 
a resistive length scale to an effective thickness of the current layer, as defined by its dissipation.

\subsection{Steady deflagration with ionization cost}
\label{sec:cost}

Let the energy spent on ionization, per unit of mass picked up, be $v_c^2/2$.
This defines $v_c$ as a generalization of Alfv\'en's critical ionization velocity~\cite{Alfven1954}, 
to which it reduces when every atom is ionized at the cost of the ionization energy alone. 
The cost is reckoned per unit of mass picked up, whether or not all of it is ionized, and may 
include dissociation and the energy radiated during ionization;
Section~\ref{sec:alpha} relates it to the ionization fraction.

Mass and momentum conservation, Eqs.~\eqref{eq:mass} and~\eqref{eq:momentum}, are unchanged, 
but the energy equation~\eqref{eq:energy} acquires a sink,
\begin{equation}
  \left(\tfrac{1}{2}\rho v^2 + \frac{\gamma p}{\gamma-1}\right) v
  + \tfrac{1}{2}\dot m\, v_c^2 + \frac{E B_2}{\mu_0}
  = \frac{E B_1}{\mu_0}.
  \label{eq:energy-cost}
\end{equation}
In the variables of Section~\ref{sec:jump},
\begin{equation}
  \tfrac{1}{2}(1+\epsilon)\,\beta_{\mathrm{ram}}
  + \frac{\gamma}{\gamma-1}\,\beta_{\mathrm{th}} = 2(r-1),
  \label{eq:energy-cost-simple}
\end{equation}
where $\epsilon \equiv v_c^2/v^2$ and $\chi \equiv v_c/v^*$ so that $\chi^2 = \epsilon r^2$.
With $1 + \beta_{\mathrm{th}} + \beta_{\mathrm{ram}} = r^2$ as before,
\begin{equation}
  \beta_{\mathrm{th}}(r;\epsilon) =
  \frac{(\gamma-1)(r-1)\left[\,3 - r - \epsilon\,(r+1)\right]}
       {\gamma + 1 - \epsilon\,(\gamma-1)} ,
  \label{eq:beta-th-cost}
\end{equation}
which reduces to Eq.~\eqref{eq:beta-th} when $\epsilon = 0$. 
Note that $\chi$ is fixed along a Hugoniot, since the curve is traced at fixed $E$ and $B_1$, while $\epsilon$ varies along it.
The Rayleigh line~\eqref{eq:rayleigh} is unchanged, as is $\mu_H = \beta_{\mathrm{ram}}/r^3$.

\begin{figure}[!t]
  \centering
  \includegraphics{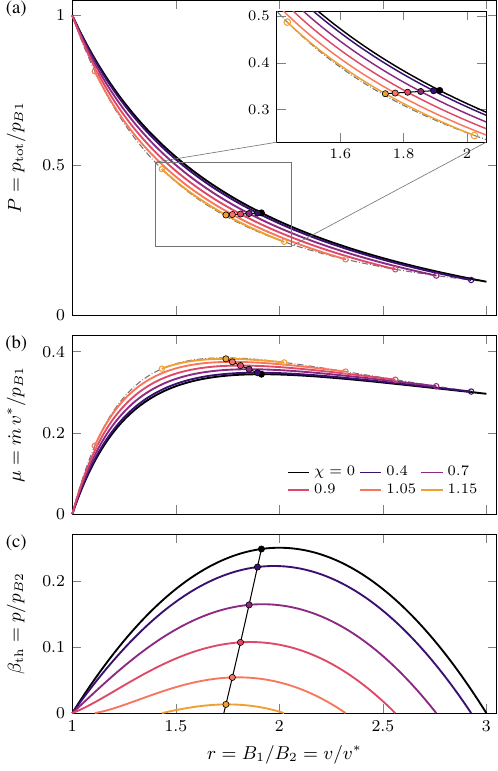}
  \caption{Deflagration Hugoniots with ionization cost, $\gamma = 5/3$, for
    $\chi = v_c/v^{*} = 0$, $0.4$, $0.7$, $0.9$, $1.05$, and $1.15$.
    (a)~Total pressure $P$, with an inset showing the Chapman--Jouguet states and extent of the $\chi=1.15$ curve;
    (b)~mass flux $\mu$; (c)~exhaust thermal beta $\beta_\mathrm{th}$.
    Filled circles mark the Chapman--Jouguet state of each curve, and the thin
    black line their locus, $\beta_\mathrm{th} = (r^2 - 3)/(\gamma + 1)$.
    Open circles mark where curves end on the cold-exhaust boundary
    $\beta_\mathrm{th} = 0$ (dash-dotted).}
  \label{fig:hugoniot-cost}
\end{figure}

Figure~\ref{fig:hugoniot-cost} shows the family of curves. 
When ionization cost is significant, as measured by $v_c/v^*$, the Hugoniot is pulled to the curve $P = 1/r^2$ of cold exhaust, 
which restricts the range of permissible states along the Hugoniot.
For $v^* > v_c$ the curve still begins at $r = 1$, and the strong, inaccessible branch is cut short,
but for $v^* < v_c$ the weak end is cut short as well, and the curve shrinks toward a point as $\chi$ increases.

The ends of the curve lie where $\beta_{\mathrm{th}} = 0$ in Eq.~\eqref{eq:beta-th-cost}, at
\begin{equation}
  \chi^2 = \frac{r^2\,(3-r)}{r+1},
  \label{eq:cold}
\end{equation}
whose maximum is $\chi^2 \approx 1.39$ at $r = \sqrt{3}$. 
Therefore, no steady state exists for $v^* < 0.85\,v_c$. 
At $v^*=0.85v_c$, the Hugoniot curve shrinks to a single point, a cold Chapman--Jouguet state at $r = \sqrt{3}$ 
with $\beta_{\mathrm{ram}} = 2$ and $M_f = 1$. 
That is, the weak and strong branches both vanish in the ionization-cost-dominated limit, 
and the steady deflagration remains magnetosonically choked with a cold exhaust.

\subsection{Partial ionization and the critical ionization velocity}
\label{sec:alpha}

Not all of the gas that meets the sheet need be ionized, and what becomes
of the remainder depends on how strongly it is coupled to the plasma. If
the neutrals cross the sheet without collision they take no part in the
balance, and $\dot m$ is the mass flux of the gas that is ionized. If
instead the mean free path for charge exchange is short compared with the
thickness of the sheet, the neutrals are picked up into the moving plasma
along with the ions and leave at the speed and temperature of the
exhaust. We consider this second limit, and let $\alpha$ be the fraction
of the mass flux $\dot m$ that is ionized.

The mass, momentum and enthalpy in Eqs.~\eqref{eq:mass},
\eqref{eq:momentum} and~\eqref{eq:energy-cost} are then those of the
whole exhaust, plasma and neutrals together, and the exhaust remains
ideal, $E = vB_2$, so long as the ionized part conducts. The theory of
Section~\ref{sec:cost} holds as it stands. 
The ionization fraction $\alpha$ enters only by reducing the cost per unit mass picked up.
With $\varepsilon_i$ the ionization energy,
\begin{equation}
  \tfrac{1}{2} m_i v_c^2 = \alpha\,\varepsilon_i.
  \label{eq:vc-alpha}
\end{equation}
A weakly ionized exhaust is carried along at small cost.

The jump conditions bound the ionization fraction $\alpha$.
By~\eqref{eq:cold} a steady state requires $v_c^2 \le 1.39\,v^{*2}$, and therefore
\begin{equation}
  \alpha \le 1.39\,\frac{\tfrac{1}{2} m_i v^{*2}}{\varepsilon_i} .
  \label{eq:alpha-bound}
\end{equation}
A fully ionized exhaust requires $v^*$ to exceed $0.85$ of Alfv\'en's
critical velocity~\cite{Brenning1992}, roughly $33$~km/s for deuterium supplied as molecular gas.

When tightly coupled by charge exchange, ions and neutrals exist at a common temperature,
and when the electrons are equilibrated with them as well, one has
\begin{equation}
  kT = \frac{m_i v^2}{1+\alpha}\,
       \frac{\beta_{\mathrm{th}}}{\beta_{\mathrm{ram}}} ,
  \label{eq:T-alpha}
\end{equation}
which falls steadily as $\alpha$ rises for a given driver, i.e., at fixed $v^*$.
Now, ionization proceeds only while the electrons are hot enough to sustain it, 
stopping the decline, in effect, at a temperature $T^*$ of a few electron volts or less. 
The ionization fraction is then the value of $\alpha$ at which Eq.~\eqref{eq:T-alpha} gives $T = T^*$. 
It lies beneath the bound~\eqref{eq:alpha-bound}, rises steeply with $v^*$ up to about Alfv\'en's critical 
velocity, and can approach unity beyond it, where the heat in excess of the cost of ionization appears as temperature.

Importantly, $T^*$ is not determined by the jump conditions, and requires further closure assumptions. 
It is lowest, about one electron volt, if the exhaust reaches ionization equilibrium,
and higher if the gas crosses the sheet in less time than ionization requires, in which case it depends on the 
thickness of the sheet and so on its resistivity. 
The ionization fraction $\alpha$ is therefore left as a parameter.

\subsection{Chapman--Jouguet state with ionization cost}
\label{sec:cj-cost}
The maximum mass flux along the Hugoniot remains the fast magnetosonic point.
This can be shown as follows.
First, the entropy relation~\eqref{eq:Tds} acquires the cost in the same way as the energy equation,
\begin{equation}
  T\,ds = \left[\tfrac{1}{2}\left(v^2 - v_c^2\right) - h\right]
          d\ln\dot m ,
  \label{eq:Tds-cost}
\end{equation}
along a Hugoniot at fixed $E$ and $B_1$. 
By Eq.~\eqref{eq:Tds-cost}, every state with $d\ln\dot m=0$ has $ds=0$.
A neighboring state then satisfies $dp = c_s^2\,d\rho$, $d\rho/\rho = -dv/v$, 
and $dB_2/B_2 = -dv/v$, so the momentum equation~\eqref{eq:momentum} yields
\begin{equation}
  \left(\rho v^2 - \rho c_s^2 - \frac{B_2^2}{\mu_0}\right)\frac{dv}{v} = 0.
\end{equation}
Solving for $v$ gives $v^2 = c_s^2 + B_2^2/(\mu_0\rho)$, the fast magnetosonic speed,
regardless of ionization cost.

Setting $M_f = 1$ in Eq.~\eqref{eq:Mf} and using $1 + \beta_{\mathrm{th}} + \beta_{\mathrm{ram}} = r^2$ 
gives the locus of Chapman--Jouguet states in Fig.~\ref{fig:hugoniot-cost},
\begin{equation}
  \beta_{\mathrm{th}} = \frac{r^2 - 3}{\gamma + 1}, \qquad
  \mu_{\max} = \frac{\gamma r^2 + 2 - \gamma}{(\gamma + 1)\,r^3} .
  \label{eq:sonic-locus}
\end{equation}
As the cost rises to its limit the choked state moves along this locus from $r = 1.91$ to $r = \sqrt{3}$ 
for $\gamma = 5/3$, the exhaust cools from $\beta_{\mathrm{th}} = 0.25$ to zero, and $\mu_{\max}$ rises from $0.344$ to $0.385$. 
A choked deflagration sheet is thus little altered by ionization cost in all but temperature.
That is, the exhaust leaves at between $1.7$ and $1.9$ times $v^*$, and the mass flux that a given field 
and voltage will carry changes by twelve percent at most. 
The cold limit coincides with the cold limit of choked self-field channel flow found by
Mart\'{\i}nez-S\'{a}nchez~\cite{MartinezSanchez1991}.

\subsection{Ohmic dissipation in the deflagration sheet}
\label{sec:ohmic}

Provided the exhaust is highly conductive, the jump conditions hold regardless of Ohmic dissipation within the sheet. 
However, the jump conditions give only the total pressure of the exhaust, and not its division between electrons and ions. 
Ohmic dissipation heats the electrons, and the remainder of the dissipation goes to ions. 
Since ionization is driven by the electron temperature, the Ohmic share of the heating and species coupling both matter to the plasma formation, 
which requires a look at the interior of the sheet.
While the details of sheet structure require full consideration of ionization kinetics and transport, the analysis of this subsection is enough
to establish a bound on the Ohmic dissipation.

\subsubsection{Resistive sheet structure}
Let $u(z)$, $p(z)$, and $B(z)$ be the speed, pressure, and field at a location $z$ within the sheet, 
$\dot m(z)$ the accumulated mass flux, and Ohm's law be
\begin{equation}
  E = uB + \eta j , \qquad j = -\frac{1}{\mu_0}\frac{dB}{dz} .
  \label{eq:ohm}
\end{equation}
The momentum and energy relations~\eqref{eq:momentum} and~\eqref{eq:energy-cost} hold up to each location, 
with $B_2$ replaced by the local field $B(z)$. 
Eliminating pressure gives the speed $u(z)$ in terms of $B(z)$ and accumulated mass flux.
Defining $U \equiv (B_1^2 - B^2)/2\mu_0\dot m = u + p/\rho u$ as the stream thrust per unit mass flux, 
the speed is
\begin{equation}
  u(z) = \frac{\gamma U \pm \sqrt{\gamma^2 U^2
      - \left(\gamma^2 - 1\right)\left(2\bar v\,U - v_c^2\right)}}{\gamma + 1},
  \label{eq:u-station}
\end{equation}
where $\bar v \equiv 2E/(B_1 + B)$ is the drift speed in the mean of $B_1$ and $B$. 
The upper root is supersonic and the lower subsonic with respect to the sound speed,
$c_s = \sqrt{\gamma p/\rho}$, and the two meet at the sonic point $u = c_s$. 
The ordinary sound speed appears, rather than the magnetosonic speed, because the roots are found at a fixed field,
encompassing the resistive limit in which the plasma is not tied to the magnetic field. 
For $u = E/B$, Eq.~\eqref{eq:u-station} reduces on the upper root to the Hugoniot of Section~\ref{sec:cost}.

\subsubsection{Effective thickness and Ohmic dissipation fraction}
Let $K = (B_1 - B_2)/\mu_0$ be the deflagration current per unit width, fixed by the jump conditions. 
A current profile $j(z)$ generally has tails, so its full extent is not a useful measure of thickness. 
We define instead an effective thickness $L_\mathrm{eff}$ of a uniform layer that carries the same
current and dissipates the same Ohmic power,
\begin{equation}
  L_\mathrm{eff} \equiv \frac{K^2}{\int j^2\,dz} = \frac{\eta K^2}{\Omega},
  \qquad \Omega \equiv \int \eta j^2\,dz ,
  \label{eq:thickness}
\end{equation}
the second form holding for uniform $\eta$ (otherwise $\eta$ is its $j^2$-weighted mean). 
For example, a Harris sheet current profile of half-width $w$ has effective width $L_\mathrm{eff} = 3w$. 
The full extent of any profile is at least $L_\mathrm{eff}$, by the Cauchy–Schwarz inequality.
The field gives up the power $EK$ within the sheet, and the Ohmic share of it is then
\begin{equation}
  f_\Omega \equiv \frac{\Omega}{EK}
    = \left(1 - \frac{B_2}{B_1}\right)\frac{\ell_\eta}{L_\mathrm{eff}},
  \qquad \ell_\eta \equiv \frac{\eta}{\mu_0 v^*},
  \label{eq:ohmic-fraction}
\end{equation}
the remainder being work done on the plasma.

Two conditions bound $f_\Omega$. First, the plasma is accelerated from
rest, $u \geq 0$, so by Eq.~\eqref{eq:ohm} the slip $\eta j = E - uB$ cannot
exceed $E$, and $f_\Omega \leq 1$. Second, if the exchange of heat
between ions and electrons is slow compared with the transit of the
sheet (the contrary is considered in Section~\ref{sec:hall}), the ionization must
be paid for Ohmically, $\Omega \geq \tfrac12 \dot m v_c^2$, so that
$f_\Omega$ is at least the ionization share of the converted power,
\begin{equation}
  f_\mathrm{ion} \equiv \frac{\dot m v_c^2}{2EK}
    = \frac{\mu\chi^2}{4\left(1 - B_2/B_1\right)} .
\end{equation}
Together these confine the effective thickness to
\begin{equation}
  1 - \frac{B_2}{B_1} \;\leq\; \frac{L_\mathrm{eff}}{\ell_\eta}
  \;\leq\; \frac{4\left(1 - B_2/B_1\right)^2}{\mu\,\chi^2} .
  \label{eq:L-bound}
\end{equation}
For a choked sheet the lower bound is $0.42$--$0.48$ and the upper bound
approaches $2.65\,(v^*/v_c)^2$ when $v^* \gg v_c$. 
Strongly driven deflagrations need little power for ionization,
but toward the cold limit, $v^* \to 0.85\,v_c$, the exhaust carries no heat in either species, as
ionization takes the entire fraction $(3-\sqrt3)/4 \approx 0.32$ of the converted power not carried as directed kinetic energy. 

\section{Hall Effect and Ion Current Conduction}
\label{sec:hall}
Ohm's law~\eqref{eq:ohm} omits the Hall and electron pressure terms,
$(\mathbf{j}\times\mathbf{B} - \nabla p_e)/n_e e$. 
In the planar sheet both are directed along the flow, and they leave the component of Ohm's
law across the gap as it stands.
All previous conclusions, such as jump conditions, ionization cost, and resistive dissipation are therefore unchanged. 
The Hall terms complete the physics by supplying the axial electric field,
\begin{equation}
  E_z = \frac{1}{n_e e}\left(jB - \frac{dp_e}{dz}\right),
  \label{eq:hall-field}
\end{equation}
through which the ions are accelerated, and determine how the current is carried in the deflagration sheet.

\subsection{Ion Current Conduction as Polarization Current}
\label{sec:polarization}
Momentum balance within the sheet fixes the current required to supply the stream thrust $p + \dot m u$,
\begin{equation}
  j = \frac{1}{B}\frac{d}{dz}\left(\rho u^2 + p\right)
       = \frac{u}{B}\,\frac{d\dot m}{dz} + \frac{\dot m}{B}\,\frac{du}{dz} + \frac{1}{B}\frac{dp}{dz} .
  \label{eq:current-origin}
\end{equation}
The pressure term is the ordinary diamagnetic current, while the ram pressure term is polarization current.
Recall that the polarization current is the rate at which the polarization $\rho E/B^2$ of a magnetized plasma of density $\rho$
is increased, both through mass loading $d\dot m/dz$ and plasma acceleration $du/dz$.

The first of these, the pick-up current, is illustrated in Fig.~\ref{fig:hall}a. 
A neutral atom feels no electric field. 
For an ion, the field $E$ is switched on at the moment of ionization, and it responds with a polarization drift $v_p = (m_i/eB^2)\,dE/dt$, 
as any charge does to a changing field. 
Integrated over the change in field, the drift carries the ion toward the cathode by
\begin{equation}
  \rho_i = \int \frac{m_i}{eB^2}\,\frac{dE}{dt}\,dt
         = \frac{m_i E}{e B^2} = \frac{m_i u}{eB} ,
  \label{eq:pickup-displacement}
\end{equation}
namely one gyroradius at the flow speed $u = E/B$. 
Although the polarization drift is usually derived for a slowly changing field, the integrated displacement does not 
depend on how quickly the field changes.
For sudden change at ionization considered here, the ion moves on a cycloid, and $\rho_i$ is its mean displacement from rest. 
Ions are formed at the rate $d\dot m/dz$ along the sheet, each is displaced once, and the sum of the
displacements is the pick-up polarization current $(u/B)\,d\dot m/dz$.
Note that this term is small if ionization is complete before the ions begin to accelerate.
The separation of newly formed charges as the origin of the force on the
plasma was described by Sherman for the critical velocity experiments~\cite{Sherman1973}.

The second term is the polarization current of already formed plasma. 
As the magnetic field falls through the sheet the drift speed $u = E/B$ rises, and 
an ion accelerating at the rate $du/dt = u\,du/dz$ drifts toward the cathode at speed
\begin{equation}
  v_p = \frac{m_i}{eB}\,\frac{du}{dt} = \frac{m_i u}{eB}\,\frac{du}{dz} .
  \label{eq:accel-drift}
\end{equation}
With $\dot m = \rho u$ this is the current $nev_p = (\dot m/B)\,du/dz$. 

The polarization current therefore has two parts thermodynamically: 
the reversible acceleration current and the irreversible pick-up current.
This shows up as the equipartition picture in which an ion, falling through a cycloidal displacement $\rho_i$, 
takes energy $eE\rho_i = m_i u^2$ from the field, distributing half as $\vec{E}\times\vec{B}$ drift and half as gyration.
The second half is the pick-up friction. 
This equipartition appears in the fluid theory as two degrees of freedom, $\gamma=2$. 
Scattering subsequently drives the ions toward three degrees of freedom, $\gamma=5/3$.

Scattering of pick-up ions occurs either through ion--ion collisions or wave--particle scattering 
as the distribution they populate, a succession of rings~\cite{Skolar2025}, drives kinetic instabilities.
These can be electromagnetic in origin~\cite{Wu1972,Florinski2016} or electrostatic,
as in the critical ionization velocity theory~\cite{Sherman1973,Raadu1978,Brenning1992} and 
in crossed-field discharge theory~\cite{Janhunen2018,Petronio2021}.
Which of these acts in a deflagration sheet is a kinetic question that the present theory does not answer, 
or need to, as the Hugoniot conditions hold, for appropriate $\gamma$, whatever the scattering; 
the effect on electron temperature and resistivity is a matter of closure.

\subsection{Morozov's Replacement Factor and Hall Parameter}
\label{sec:xi}
\begin{figure}[!t]
  \centering
  \includegraphics{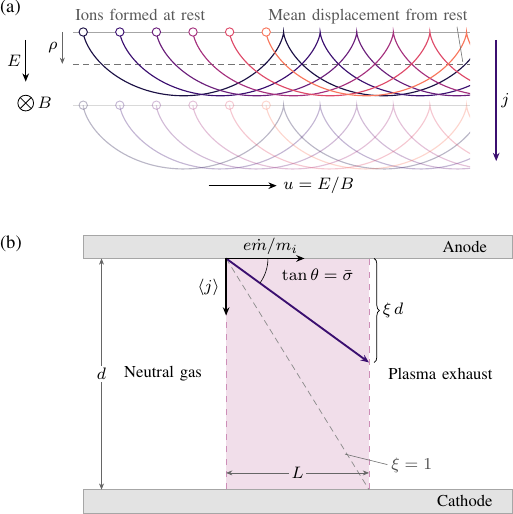}
  \caption{Hall effect in the deflagration sheet. (a)~Ions formed at rest
    at successive points along the flow, in uniform crossed fields with
    $u = E/B$, shown at two heights in the gap. Each follows a cycloid
    about a mean position one gyroradius $\rho_i = m_i u/eB$ toward the
    cathode, the polarization displacement of a charge for which the field
    is switched on at the moment of ionization. Ions are formed all along
    the flow, and the sum of their displacements is the current
    $j = (u/B)\,d\dot m/dz$. (b)~The sheet of acceleration length $L$ between
    electrodes separated by $d$. The mean current density
    $\langle j\rangle = K/L$ across the gap and the convected ion charge
    $e\dot m/m_i$ along the flow define the local parameter
    $\langle\sigma\rangle = \tan\theta$; their resultant leaves the sheet having
    crossed the fraction $\xi = \langle\sigma\rangle L/d$ of the gap, drawn here for
    $\xi = 0.45$. At $\xi = 1$ (dashed) the ions reach the cathode.}
  \label{fig:hall}
\end{figure}

Two dimensionless quantities measure Hall effect in a deflagration sheet, illustrated in Fig.~\ref{fig:hall}b. 
A local parameter $\sigma \equiv j/n_e e u$ compares the drift velocity with the flow speed. 
A global parameter is Morozov's replacement factor~\cite{Morozov1980}
\begin{equation}
  \xi \equiv \frac{m_i}{e}\frac{I}{\dot M}
      = \frac{2\left(1 - B_2/B_1\right)}{\mu}\,\frac{\rho^*}{d} ,
  \qquad
  \rho^* \equiv \frac{m_i v^*}{e B_1} ,
  \label{eq:xi}
\end{equation}
which compares current conduction with ion supply, where $d$ is electrode gap spacing. 
The two are related geometrically by $\xi = \langle\sigma\rangle L/d$, 
where $\langle\sigma\rangle$ is the mean $\sigma$ through the sheet and $L$ the length over which ion acceleration occurs.
For a choked sheet $\rho^*\approx 0.3d_i$ where $d_i$ is ion skin depth of the exhaust, so
\begin{equation}
  \langle\sigma\rangle \approx 0.8\,\frac{d_i}{L} ,
  \qquad
  \xi \approx 0.8\,\frac{d_i}{d} .
  \label{eq:sigma-xi}
\end{equation}
The quantity $\sigma$ compares the acceleration length to the ion skin depth,
while replacement factor $\xi$ compares with the gap spacing.

Planar theory requires $\xi \ll 1$. 
The polarization displacement of ions is then a small part of the gap, and the axial potential $\mathcal{O}(m_i v^2/2e)$
only a small part of the voltage. 
As $\xi$ approaches unity, cycloidal ion orbits become comparable to the gap width~\cite{Stepanov2020}
and the sheet takes on a two-dimensional structure.
Note that in the limit $\xi\to 1$ the sheet can still be thinner than the ion skin depth, $\langle\sigma\rangle > 1$.

Ion skin depth turns out to bear directly on species temperature equilibration.
Considering Spitzer resistivity, electron and ion temperatures
equilibrate if
\begin{equation}
  L\,\ell_\eta \gtrsim \tfrac{1}{2}\,d_i^2 .
  \label{eq:equilibration}
\end{equation}
Here $L$ is again the acceleration length, which is at least the effective thickness $L_\mathrm{eff}$ of Eq.~\eqref{eq:thickness}.
A sheet whose acceleration length is a few resistive lengths thus equilibrates only if its resistive length is comparable to the ion skin depth.
Otherwise the temperatures separate, and the previous bound~\eqref{eq:L-bound} applies.

\subsection{Electrode Layers and Anode Starvation}
\label{sec:electrode-layers}
Perfectly conducting electrodes must have zero tangential electric field, which is
incompatible with the axial Hall field~\eqref{eq:hall-field}, denoted by $E_H$.
Near the wall a transverse ion velocity $u_x$, measured toward the cathode,
and an axial current $j_z$ must develop to short out the Hall field, in the sense that
\begin{equation}
  E_z = E_H - u_x B + \eta j_z = 0 .
  \label{eq:wall-condition}
\end{equation}
The Hall field is cancelled either inductively, by the motion of ions into or out of the electrode, 
or dissipatively, by a current layer along the wall. 
We consider here only the quasi-neutral plasma adjoining the wall and neglect the sheath. 
The tangential field $E_z$ is continuous across the sheath, 
so that at its edge $E_z = -d\phi_s/dz$, where $\phi_s$ is the fall voltage at whichever electrode.
We take the fall to be uniform along the electrode, which gives $E_z = 0$ at the sheath edge.
On the other hand, a fall which varies along the electrode by an amount comparable
to the Hall potential $m_i v^2/2e$ does relieve this condition, and is one way
in which the layer described below may be avoided.

At the cathode, an inductive solution $u_x = E_H/B \simeq j/n_e e$ is available in which
ions cross the field through their polarization motion (Section~\ref{sec:polarization}) 
and thereby carry the current themselves, with ions forming within a distance $\xi d$ of the cathode striking it. 
This is a fraction $\xi$ of the mass flow, which delivers the polarization current to the cathode as ion current 
and must be replaced.
Arriving ions are neutralized at the cathode and return as neutral gas, which does not alter this solution. 
However, if the returning neutrals are closely coupled to the ions by charge exchange, then net ion flux to the cathode
is diminished and a resistive current layer of the kind described below develops there also, but with the 
directions of resistive drift and diffusion reversed.

At the anode, shorting the Hall field inductively would require a net flux of ions emerging from the conductor. 
Considering a solid non-emitting anode with $u_x = 0$, electrons must carry the current into 
the anode at the drift speed $v_d = j/n_e e$. 
Dividing the axial component of Ohm's law by $B$,
\begin{equation}
  v_d = \frac{E_z}{B} + \frac{\eta\,|j_z|}{B} ,
  \label{eq:drift-balance}
\end{equation}
shows that this drift has two parts. 
The first is the convective $\mathbf{E}\times\mathbf{B}$ drift, in which the field moves with the electrons. 
The second is diffusive, the resistive drift, in which electrons slip through the field. 
In the interior of the sheet $E_z = E_H$ and the drift is convective. 
At the wall $E_z = 0$, the field cannot enter the conductor, and
the drift must be diffusive, which requires the wall current
\begin{equation}
  j_z = -\frac{E_H}{\eta} \simeq -\,\omega_{ce}\tau_e\, j ,
  \qquad
  \omega_{ce}\tau_e = \frac{B}{n_e e\,\eta} ,
  \label{eq:wall-current}
\end{equation}
so that the current meets the anode at the Hall angle. 
The wall current is held in force balance by a pressure gradient, $j_z B = -\partial p/\partial x$, and the
diffusive drift is then classical diffusion down that gradient, with $D_\perp = \eta p/B^2$. 
Consistency of the anode current layer in steady flow therefore requires pressure to fall toward the anode.

Such resistive electrode current layers, in which $\vec{E}\times\vec{B}$ convection balances resistive diffusion, 
have a thickness at which the two drifts are equal, $\delta \simeq \eta/\mu_0 v_d$, thinner than the deflagration sheet 
itself by the Hall parameter $\omega_{ce}\tau_e$. 
The wall current then contributes a Hall term to the transverse component of Ohm's law, which becomes
$E = uB + (1 + \omega_{ce}^2\tau_e^2)\,\eta j$, and the dissipation per unit volume is
\begin{equation}
  \eta\left(j^2 + j_z^2\right) = \eta j^2 + \frac{E_H^2}{\eta} .
  \label{eq:wall-heating}
\end{equation}
The second term diverges as the resistivity falls at fixed Hall field, but
the dissipation per unit area of the anode, $E_H^2\delta/\eta = E_H B/\mu_0$,
does not depend on the resistivity. 
This is, in fact, the Poynting flux of the Hall field into the wall, and over the sheet it 
amounts to a fraction of order $\xi$ of the power supplied.

The electrode current layers described in this section lead to two-dimensional sheet structure
as ions drift away from the anode, are not replaced, and density falls. 
The evacuation of plasma near the anode can lead to anode starvation, observed as an anode fall voltage~\cite{Hugel1980} 
which correlates with the electron Hall parameter near the anode~\cite{Gallimore1993}.

\section{Coaxial Geometry and Load Impedance}
\label{sec:coax}
In a coaxial accelerator the fields necessarily vary across the gap, and in general
the mass flux does also.
Provided the sheet is thin compared with the radius, the jump conditions still hold on each streamline through it. 
In this section, let radius be denoted $\varrho$, with $\varrho_c$ and
$\varrho_a$ the inner and outer electrodes, as $r$ already expresses the field ratio.

Upstream of the deflagration current sheet there is only neutral gas, so the azimuthal magnetic field
and radial electric field vary like vacuum fields,
\begin{equation}
  B_1 = \frac{\mu_0 I}{2\pi\varrho} ,
  \qquad
  E = \frac{V}{\varrho\,\ln(\varrho_a/\varrho_c)} ,
  \label{eq:coax-fields}
\end{equation}
where $I$ and $V$ are current and voltage.
Their ratio is accordingly equal at every radius,
\begin{equation}
  v^* = \frac{E}{B_1} = \frac{V}{L' I} ,
  \qquad
  L' \equiv \frac{\mu_0}{2\pi}\ln\frac{\varrho_a}{\varrho_c} 
  \label{eq:coax-vstar}
\end{equation}
where $L'$ is coaxial inductance per unit length.
The reference speed, and with it the ratio $v^*/v_c$ which governs the
ionization cost, is fully determined by the ratio of voltage to current.

The upstream magnetic pressure integrated over the annular cross-section is $\tfrac{1}{2}L' I^2$.
Let the total mass flow $\dot M$ be measured in units of this force,
\begin{equation}
  \bar\mu \equiv \frac{\dot M v^*}{\tfrac{1}{2}L' I^2} ,
  \label{eq:mu-bar}
\end{equation}
which is the mean over the gap of the local parameter $\mu = \dot m v^*/p_{B1}$, weighted by magnetic pressure.
With $V = L' I v^*$ from~\eqref{eq:coax-vstar} the load voltage is then
\begin{equation}
  V = \bar\mu\,\frac{L'^2 I^3}{2\dot M} .
  \label{eq:impedance}
\end{equation}
Equivalently, the sheet presents to the circuit the impedance
\begin{equation}
  Z \equiv \frac{V}{I} = L' v^* = \bar\mu\,\frac{L'^2 I^2}{2\dot M} ,
  \label{eq:Z}
\end{equation}
equivalent to a current sheet advancing at the reference speed.

Since the jump conditions hold on each streamline, the local parameter nowhere exceeds $\mu_{\max}$, and neither does its mean,
so that $\bar\mu \le \mu_{\max}$.
The choked sheet therefore presents the greatest load voltage at given current and mass flow.
Which state is realized is decided by the flow downstream of the sheet, together with the driving circuit
and the gas supply, and is not treated here.
The radial structure of the exhaust downstream of the sheet is likewise not treated here.

\section{Conclusion}
\label{sec:conclusion}

This paper presents a self-consistent magnetohydrodynamic model of ionizing deflagration current sheets in plasma accelerators.
The model consists of a deflagration front which picks up neutral gas from rest and is powered by Poynting flux alone.
The deflagration is assumed to be steady, which fixes the electric field across the current sheet and closes the energy balance,
admitting a Rankine--Hugoniot theory in which no heat release need be prescribed.
Furthermore, because the neutral gas is assumed to be at rest, the Hugoniot has a deflagration branch only.
Such a solution possesses a Chapman--Jouguet state, which is simultaneously the state of greatest
mass flux, of choked flow at the fast magnetosonic speed, and of locally greatest exhaust entropy per unit mass.
The ideal exhaust temperature is essentially set by the reference speed $v^*$ of the Poynting flux, that is, 
the ratio of electric field to upstream magnetic field, and scarcely by the mass flux.
Ionization cost cools the exhaust for reference speeds close to Alfv\'en's critical ionization velocity 
but alters the choked state little in other respects, though a fully ionized exhaust requires $v^*$ to exceed $0.85$ of the critical velocity.
While the total quantity of heat is fixed by the jump conditions, its division between electrons and ions is not set by them, 
but depends on the Ohmic fraction of the converted power and on where in the sheet ionization occurs relative to acceleration.

Whether a sheet is choked is decided by the flow downstream of it, which is outside the scope of this paper.
In coaxial geometry, the reference speed $v^*$ measures the load impedance.
The deflagration sheet presents to the circuit a load voltage which varies as $I^3/\dot M$.
The theory presented here is limited to stationary or slowly translating, thin, locally planar sheets in 
which Morozov's replacement factor is small, so that the ion polarization current which carries the deflagration 
current displaces the ions by a small fraction of the gap width.
The ionization fraction, resistivity, and scattering of pick-up ions are closure questions which are discussed here
but on which the magnetohydrodynamic theory does not depend.
These closures depend on internal sheet structure, but the conservation laws remain valid in at least an averaged sense.

\section*{Acknowledgment}

The authors thank C.~S.~Adams, P.~C.~Campbell, I.~A.~M. Datta, M.~Natisin, M.~Quinley, U.~Shumlak, and C.~R.~Skolar for helpful discussions.
Claude, a large language model developed by Anthropic, was used throughout the preparation of this manuscript
for assistance with ideation, drafting of text, and creation of figures.
The authors reviewed and verified all generated content and take full responsibility for the manuscript contents.

\bibliographystyle{IEEEtran}
\bibliography{refs}

\end{document}